\documentclass[conference]{IEEEtran}
\IEEEoverridecommandlockouts
\usepackage{cite}
\usepackage{amsmath,amssymb}
\usepackage{graphicx}
\usepackage{booktabs}
\usepackage{multirow}
\usepackage{threeparttable}
\usepackage{xcolor}
\usepackage{tikz}
\usepackage{balance}
\usepackage{fontawesome5}
\usepackage[scaled=0.90]{helvet}
\usepackage{pgfplots}
\usepackage{pgfplotstable}
\pgfplotsset{compat=1.18}
\usepgfplotslibrary{groupplots}
\usetikzlibrary{arrows.meta,calc,decorations.pathreplacing,positioning,fit,backgrounds,shadows,patterns}
\definecolor{figA}{HTML}{2A78D6}
\definecolor{figB}{HTML}{EB6834}
\definecolor{figBad}{HTML}{C62828}
\definecolor{figInk}{HTML}{1B1B1B}
\definecolor{figGray}{HTML}{6B6A66}
\definecolor{figLight}{HTML}{F3F2EE}
\definecolor{figOK}{HTML}{1B8A5A}

\tikzset{
  figfont/.style={font=\sffamily\scriptsize, text=figInk},
  card/.style={draw=#1!60, fill=white, rounded corners=3pt, line width=0.55pt, inner sep=2.4pt,
               align=center, font=\sffamily\scriptsize, text=figInk},
  card/.default=figA,
  panel/.style={fill=figLight, rounded corners=4pt, draw=none, inner sep=3pt},
  badge/.style={circle, fill=#1, text=white, minimum size=5.2mm, inner sep=0pt,
                font=\scriptsize, draw=white, line width=0.8pt},
  badge/.default=figA,
  pill/.style={rounded corners=4.5pt, inner xsep=3.5pt, inner ysep=1.6pt,
               font=\sffamily\scriptsize\bfseries, text=white, fill=#1},
  pill/.default=figA,
  flow/.style={-{Stealth[length=4pt,width=3.5pt]}, line width=0.75pt, draw=#1},
  flow/.default=figA!80!black,
  lift/.style={drop shadow={shadow xshift=0.3mm, shadow yshift=-0.4mm, opacity=0.14, fill=black}},
  chunk/.style={draw=#1, fill=#1!15, line width=0.5pt, minimum width=0.33cm, minimum height=0.33cm,
                inner sep=0pt, rounded corners=1pt, font=\sffamily\scriptsize},
  wrong/.style={draw=figBad, line width=1.0pt, rounded corners=2pt},
}

\usepackage{url}
\usepackage[hidelinks]{hyperref}
\newcommand{\ATornoverwrite}{26.7}  
\newcommand{\ATornchunklww}{21.9}  
\newcommand{\AQwenCurchunklww}{74.5}  
\newcommand{\AStaleincremental}{20.8}  
\newcommand{\AExactdocguard}{97.1}  
\newcommand{\AQwenCurdocguard}{68.2}  
\newcommand{\AAsOftxtravel}{26.7}  
\newcommand{\AExactproposed}{86.1}  
\newcommand{\AStaleproposed}{6.5}  
\newcommand{\AExposedproposed}{2.7}  
\newcommand{\AMissingproposed}{4.8}  
\newcommand{\AQwenCurproposed}{58.0}  
\newcommand{\AExposedproposednoholdback}{2.9}  
\newcommand{\AAsOfproposednorevert}{95.5}  
\newcommand{\AccQwenClean}{98.4}  
\newcommand{\AccQwenCleanLo}{96}  
\newcommand{\AccQwenCleanHi}{100}  
\newcommand{\AccQwenTorn}{58.4}  
\newcommand{\AccQwenTornLo}{50}  
\newcommand{\AccQwenTornHi}{66}  
\newcommand{\AccQwenExposed}{15.5}  
\newcommand{\AccQwenOther}{7.4}  
\newcommand{\VandalQwen}{79.4}  
\newcommand{\AccFlanClean}{54.8}  
\newcommand{\AccFlanTorn}{23.5}  
\newcommand{\AccFlanExposed}{9.9}  
\newcommand{\AccFlanOther}{6.5}  
\newcommand{\AccBertClean}{35.0}  
\newcommand{\AccBertTorn}{18.2}  
\newcommand{\AccBertExposed}{5.4}  
\newcommand{\AccBertOther}{2.4}  
\newcommand{\AAsOfCurrentOnlyMax}{27.4}  
\newcommand{\AExposedDocs}{5}  
\newcommand{\AInversion}{31}  
\newcommand{\AQRevisions}{82}  
\newcommand{\AQAsOf}{82}  
\newcommand{\ASeeds}{10}  
\newcommand{\AVandalDocs}{5}  
\newcommand{\APStale}{$p<0.001$}  
\newcommand{\APAsOf}{$p<0.001$}  
\newcommand{\APTorn}{$p<0.001$}  
\newcommand{\APExposed}{$p=0.062$}  
\newcommand{\AEqGap}{11.0}  
\newcommand{\AEqGapLo}{8.4}  
\newcommand{\AEqGapHi}{13.4}  
\newcommand{\BArticles}{535}  
\newcommand{\BRevisions}{120{,}186}  
\newcommand{\BFetched}{120{,}388}  
\newcommand{\BHidden}{202}  
\newcommand{\BRawGB}{12.0}  
\newcommand{\BChunkInstances}{15.1\,million}  
\newcommand{\BUniqueChunks}{188{,}835}  
\newcommand{\BLegacyArticles}{42}  
\newcommand{\BMaxRevs}{300}  
\newcommand{\BDelayMedian}{60}  
\newcommand{\BHoldbackMin}{10}  
\newcommand{\BTierEndOne}{December 2022}  
\newcommand{\BTierEndTen}{April 2026}  
\newcommand{\BWindowStart}{July 2021}  
\newcommand{\DetPrecision}{98.8}  
\newcommand{\DetRecall}{96.3}  
\newcommand{\DetReverted}{19{,}825}  
\newcommand{\RevertedShare}{16.5}  
\newcommand{\RiskyAll}{17.9}  
\newcommand{\RiskyReverted}{54.6}  
\newcommand{\HoldTenMinExpPct}{99.4}  
\newcommand{\HoldOneHourExpPct}{97.1}  
\newcommand{\HoldOneDayExpPct}{75.6}  
\newcommand{\HoldNone}{90.8}  
\newcommand{\HoldTenMin}{53.9}  
\newcommand{\HoldTenMinDelay}{8.8}  
\newcommand{\HoldOneHour}{36.5}  
\newcommand{\GatedOneHour}{56.9}  
\newcommand{\GatedOneHourDelay}{6.8}  
\newcommand{\HoldOneDay}{9.4}  
\newcommand{\HoldSeeds}{3}  
\newcommand{\RevertMedianMin}{13.2}  
\newcommand{\RevertMedianRiskyMin}{4.2}  
\newcommand{\RevertMedianOtherMin}{50}  
\newcommand{\RevertWithinTenMin}{47.6}  
\newcommand{\RevertWithinDay}{90.6}  
\newcommand{\BGateTierGB}{0.25}  
\newcommand{\XNoDetTenMinServed}{100.0}  
\newcommand{\XNoneTagServed}{91.1}  
\newcommand{\XSupTenMinServed}{43.6}  
\newcommand{\XTenMinServed}{53.9}  
\newcommand{\XTenMinTagServed}{55.7}  
\newcommand{\XOneHourSlowExp}{97.8}  
\newcommand{\XOneHourFastExp}{0.1}  
\newcommand{\XFastRevisionShare}{63.7}  
\newcommand{\XSlowExposureShare}{99.3}  
\newcommand{\BTornoverwrite}{10.2}  
\newcommand{\BFinaloverwrite}{75.3}  
\newcommand{\BTornchunklww}{9.7}  
\newcommand{\BFinalchunklww}{78.1}  
\newcommand{\BStaleincremental}{0.8}  
\newcommand{\BFinalincremental}{97.5}  
\newcommand{\BExposedRandomdocguard}{0.6}  
\newcommand{\BExposedAfterdocguard}{67.3}  
\newcommand{\BPointsdocguard}{29{,}191}  
\newcommand{\BAsOftxtravel}{99.1}  
\newcommand{\BPointstxtravel}{1{,}485{,}062}  
\newcommand{\BPointsfullhistory}{44{,}613}  
\newcommand{\BExposedAfterproposed}{4.8}  
\newcommand{\BServedproposed}{46.0}  
\newcommand{\BLagMedianSproposed}{534}  
\newcommand{\BColdShareproposed}{93.4}  
\newcommand{\BPointsproposed}{29{,}504}  
\newcommand{\BRecoveryproposed}{41}  
\newcommand{\BEncodedproposed}{48{,}182}  
\newcommand{\BServedproposednoholdback}{88.1}  
\newcommand{\BServedproposednorevert}{100.0}  
\newcommand{\BExposedAfterproposedriskgated}{24.3}  
\newcommand{\BServedproposedriskgated}{46.0}  
\newcommand{\BAsOfCurrentOnlyMax}{6.1}  
\newcommand{\BExactWholeMin}{99.3}  
\newcommand{\BExactWholeMax}{99.4}  
\newcommand{\BTierGB}{1}  
\newcommand{\BTierRevisions}{17{,}603}  
\newcommand{\BTierArticles}{361}  
\newcommand{\BTierInversion}{3.9}  
\newcommand{\BTierChunkInstances}{1{,}541{,}861}  
\newcommand{\BTierReverted}{3{,}239}  
\newcommand{\BPStale}{$p=0.313$}  
\newcommand{\BPAsOf}{$p=0.313$}  
\newcommand{\BCauseIdxoverwrite}{15.1}  
\newcommand{\BCauseIdxchunklww}{12.2}  
\newcommand{\BCauseIdxincremental}{3.1}  
\newcommand{\BCauseNotArrEdocguard}{55.4}  
\newcommand{\BCauseInFlightEdocguard}{12.0}  
\newcommand{\BCauseHeldproposed}{0.1}  
\newcommand{\STQuarterfullhistoryPoints}{24{,}991}  
\newcommand{\STQuarterfullhistoryperrevisionPoints}{320{,}179}  
\newcommand{\STOnedocguardPoints}{29{,}191}  
\newcommand{\STOnefullhistoryPoints}{44{,}613}  
\newcommand{\STOneproposedPoints}{29{,}504}  
\newcommand{\STTenfullhistoryPoints}{156{,}627}  
\newcommand{\STTenproposedPoints}{59{,}182}  
\newcommand{\STTendocguardPoints}{58{,}726}  
\newcommand{\BTierMaxGB}{10}  
\newcommand{\CReadsincremental}{2{,}173{,}777}  
\newcommand{\CTornPctincremental}{0.37}  
\newcommand{\CReadsdocguard}{460{,}084}  
\newcommand{\CMissingPctdocguard}{2.28}  
\newcommand{\CReadsproposedinplacecommit}{1{,}138{,}877}  
\newcommand{\CTornPctproposedinplacecommit}{0.79}  
\newcommand{\CReadsproposed}{3{,}385{,}779}  
\newcommand{\CReaders}{4}  
\newcommand{\CTierGB}{1}  
\newcommand{\RStressInversion}{7.7}  
\newcommand{\RStressTornoverwrite}{9.9}  
\newcommand{\RStressStaleincremental}{2.0}  
\newcommand{\RStressExactdocguard}{99.4}  
\newcommand{\RSeeds}{3}  
\newcommand{\RSeedRangeFinaloverwrite}{75.3--75.9}  
\newcommand{\RSeedRangeExposedAfterdocguard}{66.8--67.7}  
\newcommand{\SnapRevsPerSOn}{57}  
\newcommand{\SnapRevsPerSOff}{132}  
\newcommand{\SnapTierGB}{0.25}  
\newcommand{\BArchiveMBdocguard}{95}  
\newcommand{\BArchiveMBproposed}{97}  

\newcommand{\sys}{ChronoStream-RAG}

\begin{document}
\bstctlcite{IEEEexample:BSTcontrol}

\title{Torn, Stale, or Exposed: What Vector Indexes Show When Wikipedia Edits Arrive Late or Are Undone}

\author{\IEEEauthorblockN{Panhapiseth Lim, Lynette Osako, Rajan Yadav, Priyanka Kumar}
\IEEEauthorblockA{\textit{Department of Computer Science}\\\textit{University of Texas Permian Basin}\\Odessa, Texas, USA\\\{lim\_p65274, osako\_l90404, yadav\_r77867, kumar\_p\}@utpb.edu}}

\maketitle

\begin{abstract}
A retrieval-augmented generation (RAG) system answers questions from passages, called chunks, stored in a vector index. When a document's revisions reach the index late, twice or out of order, readers may see a torn page that mixes two revisions, an older, stale page, or an exposed edit that a later edit undoes. We replay \BRevisions\ real revisions of \BArticles\ Wikipedia articles with simulated delays and check what a Qdrant vector database holds against the true history, measuring wrong pages on the first \BTierGB\,GB of text, and storage up to \BTierMaxGB\,GB. Overwriting chunks by position, or deleting old chunks in the order revisions finish processing, leaves pages that stay wrong. Applying whole revisions in edit order shows the right page in over 99\% of reads at random times, and undone edits cause nearly all remaining errors. Holding each revision for 10 minutes cuts the share of undone revisions ever served from \HoldNone\% to \HoldTenMin\%, yet \HoldTenMinExpPct\% of their total served time remains. Our design, ChronoStream-RAG, combines known methods. Recording which revisions contain each chunk keeps a full history in \BPointsfullhistory\ index vectors on the first \BTierGB\,GB, against \BPointstxtravel\ for full copies. Keeping two revisions in the index and older ones in an archive needs \BPointsproposed\ vectors, near the \BPointsdocguard\ of a current-only index. Publishing each update all at once removed every torn page under concurrent readers but more than halved indexing speed. On a small question set, torn pages lower the accuracy of three answer models.

\end{abstract}


\section{Introduction}
\label{sec:intro}
Retrieval-augmented generation (RAG) answers a question in two steps: it finds passages in an index, then gives them to a language model. Many systems keep these passages in a \emph{vector database}, a server that stores each passage with an \emph{embedding}, a list of numbers (a vector) that captures its meaning, and returns the passages whose embeddings are closest to the question's. We call what the database holds the \emph{index}. The model reads only what the index returns, so the index must keep up with its sources (Section~\ref{sec:rag}).

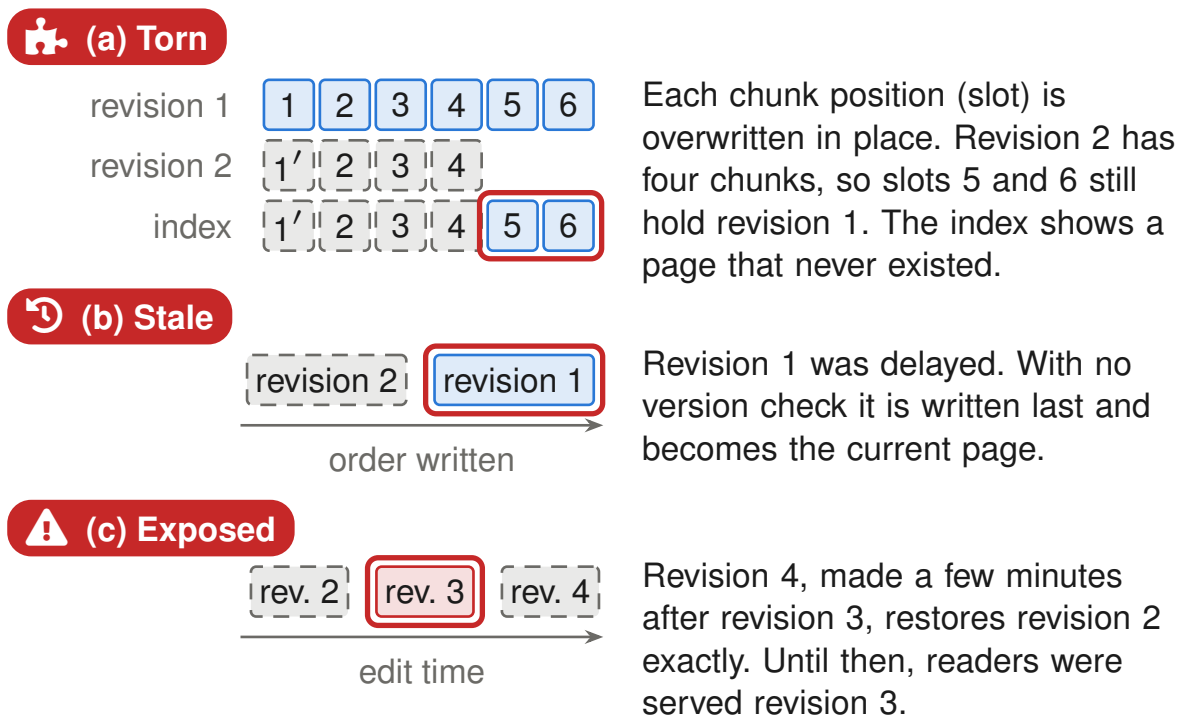
\begin{figure}[t]
\centering
\begin{tikzpicture}[figfont,
  lab/.style={anchor=east, font=\sffamily\scriptsize, text=figGray},
  note/.style={anchor=north west, text width=3.55cm, align=left, font=\sffamily\scriptsize, inner sep=0pt},
  rv/.style={draw=#1, fill=#1!15, line width=0.5pt, minimum height=0.33cm, inner sep=1.6pt,
             rounded corners=1pt, font=\sffamily\scriptsize},
  tl/.style={-{Stealth[length=3.5pt]}, figGray, line width=0.5pt}]
\node[pill=figBad, anchor=west] at (-1.5,0.45) {\faPuzzlePiece~~(a) Torn};
\node[lab] at (0.12,0) {revision 1};
\foreach \i in {1,...,6} \node[chunk=figA] at (0.37*\i,0) {\i};
\node[lab] at (0.12,-0.40) {revision 2};
\node[chunk=figGray, densely dashed] at (0.37,-0.40) {1$'$};
\foreach \i in {2,...,4} \node[chunk=figGray, densely dashed] at (0.37*\i,-0.40) {\i};
\node[lab] at (0.12,-0.80) {index};
\node[chunk=figGray, densely dashed] at (0.37,-0.80) {1$'$};
\foreach \i in {2,...,4} \node[chunk=figGray, densely dashed] at (0.37*\i,-0.80) {\i};
\foreach \i in {5,6} \node[chunk=figA] (o\i) at (0.37*\i,-0.80) {\i};
\draw[wrong] ($(o5.south west)+(-0.045,-0.045)$) rectangle ($(o6.north east)+(0.045,0.045)$);
\node[note] at (2.70,0.16) {Each chunk position (slot) is overwritten in place. Revision~2 has four chunks, so slots 5 and 6 still hold revision~1. The index shows a page that never existed.};
\node[pill=figBad, anchor=west] at (-1.5,-1.40) {\faHistory~~(b) Stale};
\node[rv=figGray, densely dashed] at (0.62,-1.82) {revision 2};
\node[rv=figA] (late) at (1.86,-1.82) {revision 1};
\draw[wrong] ($(late.south west)+(-0.05,-0.05)$) rectangle ($(late.north east)+(0.05,0.05)$);
\draw[tl] (0.05,-2.12) -- (2.45,-2.12) node[pos=0.5, below=0.5pt, font=\sffamily\scriptsize, text=figGray] {order written};
\node[note] at (2.70,-1.62) {Revision~1 was delayed. With no version check it is written last and becomes the current page.};
\node[pill=figBad, anchor=west] at (-1.5,-2.80) {\faExclamationTriangle~~(c) Exposed};
\node[rv=figGray, densely dashed] at (0.44,-3.22) {rev.\ 2};
\node[rv=figBad] (v) at (1.27,-3.22) {rev.\ 3};
\node[rv=figGray, densely dashed] at (2.10,-3.22) {rev.\ 4};
\draw[wrong] ($(v.south west)+(-0.05,-0.05)$) rectangle ($(v.north east)+(0.05,0.05)$);
\draw[tl] (0.05,-3.52) -- (2.45,-3.52) node[pos=0.5, below=0.5pt, font=\sffamily\scriptsize, text=figGray] {edit time};
\node[note] at (2.70,-3.02) {Revision~4, made a few minutes after revision~3, restores revision~2 exactly. Until then, readers were served revision~3.};
\end{tikzpicture}
\caption{Three wrong pages a reader can see when a document is stored as chunks, its revisions arrive out of order, and some edits are later undone. Revision~1 is blue and later revisions gray with dashed borders. Red frames mark what the reader should not have seen.}
\label{fig:failures}
\end{figure}

Systems split each document into short passages called \emph{chunks}, so one saved version of a document, a \emph{revision}, becomes many index writes. Two problems arise. Writes can lose their order, because revisions reach the indexing software as messages that can be late or arrive twice, and one revision's chunks can finish processing after a later revision's. Many edits also do not last, because a later edit undoes them, often within minutes (Section~\ref{sec:reverts}). We call any query that searches the index a \emph{reader}, and what it sees of one document a \emph{page}. Fig.~\ref{fig:failures} shows three wrong pages that can result. (a) A \emph{torn} page mixes chunks of two revisions and matches no revision that ever existed. (b) A \emph{stale} page shows an older revision, for example one written to the index last. (c) An \emph{exposed} page shows a revision that a later edit undoes, such as vandalism.

Current tools handle parts of this problem. Indexing libraries such as LangChain skip stored chunks and delete an updated document's old chunks, but LangChain's own guide warns that readers may see old and new content together during this cleanup (Section~\ref{sec:indexing}). Other systems track versions or delay unchecked content (Section~\ref{sec:related}). Yet in a search of arXiv, the ACL Anthology and DBLP on 17 October 2026, we found no study that replays real revision histories through a vector index, measures how often readers see torn, stale or exposed pages, and traces each wrong page to its cause.

We report such a study. Its main finding is that ordering is the easy part. On real edit histories, a policy that applies each document's revisions in edit order is correct in almost every read at random times. Undone edits cause the remaining errors and are harder to remove. A short hold before serving new edits hides many of them but hardly shortens the time they are served, because edits undone late fill nearly all of that time.

We make three contributions. First, we measure what readers see. We replay \BRevisions\ real Wikipedia revisions with simulated delays and duplicate messages. We send the first \BTierGB\,GB through a vector database to count wrong pages, and up to \BTierMaxGB\,GB to measure storage. With no language model, we report how often each update policy shows torn, stale, exposed or missing (empty) pages and how long undone edits stay visible. Second, we combine known methods into one update path, \sys, and measure what each gains and costs. The path orders revisions by edit time, withdraws revisions that a later edit undoes exactly, holds each new revision briefly, makes each update visible all at once, and records which revisions contain each chunk, with an archive for older history. Third, we explain why pages go wrong. From the times recorded for each revision, we give every wrong page one of four causes: the revision the reader needed had not arrived, was still being processed, or was held on purpose, or else the index was wrong. A small question set then shows how wrong pages change the answers of three models. The code, results and scripts that regenerate every number are public.\footnote{\url{https://github.com/BryanLim0214/ChronoStream-RAG/tree/paper-v2-measured}}

\section{Background and Related Work}
\label{sec:related}
\subsection{RAG over changing knowledge}
\label{sec:rag}
Prior work shows why the passages that RAG retrieves~\cite{lewis2020rag} must stay current. Models answer poorly when facts have changed and no current evidence is supplied~\cite{vu2024freshllms,kasai2023realtimeqa}. In one study, updating the index gave most of the gain from new data~\cite{liska2022streamingqa}, and even one outdated passage given to a model can lower its accuracy~\cite{ouyang2025hoh}. Benchmarks of time-sensitive questions~\cite{chen2021timeqa} and a survey of temporal question answering~\cite{piryani2026temporalqa} show how correct answers depend on time, and models often fail when the passages they are given disagree~\cite{xu2024knowledgeconflicts,hou2024wikicontradict}. Several systems manage changing knowledge directly. ERASE rewrites knowledge-base entries as documents arrive~\cite{li2025erase}. VersionRAG builds a graph of document versions with labels it extracts~\cite{huwiler2025versionrag}. Zep records when each fact was valid and when it was stored, and lets the most recently stored fact win~\cite{rasmussen2025zep}. These systems decide which version answers a question. We ask whether an index fed by an out-of-order stream holds the right versions at all.

\subsection{Keeping a vector index up to date}
\label{sec:indexing}
LangChain's indexing tools skip chunks stored before and delete an updated document's old chunks, and its guide warns that readers may see old and new content together while this cleanup runs~\cite{langchain_indexing_howto}. Elasticsearch can reject an older write by comparing version numbers~\cite{elastic_index_api_versioning}, the rule Thomas proposed for replicated databases in 1979~\cite{thomas1979majority} and the one our Document guard policy applies. Manu, the design behind Milvus, could restore the database as of a past time~\cite{guo2022manu}, but Milvus later deprecated this feature~\cite{milvus2023v230}.

LiveVectorLake is the design closest to ours. It fingerprints paragraphs with \emph{hashes}, keeps current chunks in a vector index, and keeps all versions in a column-oriented store for questions about past times~\cite{prajapati2025livevectorlake}. Its consistency discussion covers agreement between these two stores but leaves out revisions that arrive out of order and readers that see part of an update. Chronos adds branches to agent workflows that change several data stores, among them the vector database Qdrant, and makes each merge visible in all stores at once by writing new versions first and publishing them in one step~\cite{zhou2026chronos}. Index structures that absorb inserts and deletes in place~\cite{xu2023spfresh}, or that index vectors with time ranges~\cite{chung2026tiger}, change how vectors are searched and leave open which revision the index shows.

\subsection{Time and visibility in databases and streams}
\label{sec:time}
Temporal databases separate \emph{valid time}, when a fact was true, from \emph{transaction time}, when the database recorded it~\cite{jensen1999temporal,kulkarni2012temporal}. Stream processing makes the same split between event time and processing time, and uses a \emph{watermark}, a running estimate of how far event time has progressed, to decide when enough input has arrived~\cite{akidau2015dataflow,akidau2021watermarks}. A system can wait for late data, or publish early and withdraw the result later~\cite{barga2007cedr,wang2021kafka}, and our design does both. \emph{Atomic visibility} means that a reader sees all of a transaction's updates or none of them~\cite{bailis2016ramp}. A torn page appears when this fails for one document's chunks, or when an update leaves chunks of an older revision beside the new ones (Fig.~\ref{fig:failures}a).

\subsection{Reverts on Wikipedia}
\label{sec:reverts}
A \emph{revert} undoes earlier edits, and an \emph{exact revert} restores an earlier revision exactly, so hashes of the full text find it~\cite{kittur2007hesays}. By default, MediaWiki, the software that runs Wikipedia, tags an edit whose text matches one of the 15 previous revisions as a manual revert and the undone edits as reverted, within a depth limit and only for reverts it treats as approved~\cite{mediawiki_manual_reverts}. Reverts are often fast. On English Wikipedia in January 2011, most reverts by anti-vandalism bots and by Huggle, a tool for finding and undoing vandalism, came within a minute of the edit, while reverts made by hand mostly took between a minute and a day. On Wednesdays and Thursdays in the first half of 2011, the median time to revert was 12.4 minutes while the bot ClueBot NG was running and 21.4 minutes while it was down~\cite{geiger2013levee}.

Carlini et al.\ estimated, without editing Wikipedia, that an attacker can time an edit to land in a scheduled data dump, and proposed delaying content and applying moderators' reverts before use~\cite{carlini2024poisoning}. Attacks that plant false passages in RAG knowledge bases show why such edits matter~\cite{zou2025poisonedrag}. Xu et al.\ bound how long unchecked content stays visible in a continuously updated RAG vector database, and measure how much later correct content appears when everything is hidden until checked~\cite{xu2026bpv}. Our hold instead waits a fixed time after each edit for a revert, and we measure what it gains and costs on real revert times.

\section{Problem Setting}
\label{sec:problem}
\subsection{Documents, revisions and the update path}
\label{sec:path}
A document $d$ has a sequence of revisions, each created by one edit. A revision $r$ has an edit time $e(r)$, a hash of its full text, and a list of chunks, each with its own hash. The \emph{update path} is the software that receives each revision's message, embeds its chunks and writes them into the index. A \emph{policy} is one set of rules for doing this, and Section~\ref{sec:policies} lists the policies we compare. For each revision we record three times (Fig.~\ref{fig:design}, bottom): the \emph{edit time} $e(r)$, when the edit was made; the \emph{arrival time} $a(r)$, when its message reaches the update path; and the \emph{ready time} $v(r)$, when all of its chunk embeddings are ready. The update path may then \emph{serve} the revision, that is, show it to readers, at some time $s(r) \ge v(r)$.

Readers ask what a document says now (a \emph{current} read) or what it said at an earlier time $\tau$ (an \emph{as-of} read). Both read only the chunks of that document, which separates errors in the index from errors in ranking.

\subsection{Index states}
\label{sec:statesdef}
We read the index at chosen times and call each read a \emph{probe}. A probe returns a set $V$ of chunk hashes, which we compare with the chunk sets of the document's revisions. The \emph{target} of a current probe at time $t$ is the latest revision that is not later undone and was ready by $t$. It is the best page an update path could show at $t$ if it knew in advance which edits will be undone. For an as-of probe at time $\tau$, the target is the latest revision made by $\tau$ that is not later undone.

Each probe gets the first of these states that applies. The page is \emph{missing} if $V$ is empty although a target exists, and \emph{exact} if $V$ equals the target's chunks. It is \emph{exposed} if $V$ equals a revision that is later undone or contains a chunk that only such revisions had, and \emph{stale} if $V$ equals a revision older than the target. It is \emph{other} if $V$ equals a newer revision that is not yet fully ready, which per-chunk writes can show, and \emph{torn} if $V$ equals no revision that ever existed. A served revision with no chunks, such as a blanked page, counts as missing.

\subsection{Causes of wrong states}
\label{sec:causesdef}
For a current probe at time $t$, let $r^\star$ be the latest revision made by $t$ that is not later undone, ready or not. A probe is \emph{correct} if $V$ matches $r^\star$. An exact probe matches the target, the best ready revision, so it can still be wrong while $r^\star$ is on its way. Each probe that is not correct gets one cause, and we check three cases in order. If the state is exposed, the cause is the status at time $t$ of the revert that undoes the shown revision: not yet made or arrived (\emph{not yet arrived}), still being embedded (\emph{in flight}), held by the update path (\emph{held by policy}), or ready and not held (\emph{index error}). If $V$ is torn, stale, other or missing, the cause is held by policy when the update path is holding the target or $r^\star$, and an index error otherwise. In the last case $V$ equals the target, and the cause is \emph{not yet arrived} when $a(r^\star) > t$ and \emph{in flight} when $r^\star$ has arrived but is still being embedded.

\section{Design}
\label{sec:design}
\begin{figure*}[t]
\centering
\begin{tikzpicture}[figfont,
  stepbox/.style={card=figA, text width=2.12cm, minimum height=1.92cm, anchor=north},
  ttl/.style={font=\sffamily\scriptsize\bfseries},
  lab/.style={font=\sffamily\scriptsize, text=figGray, align=center}]
\def\dx{2.52}
\newcommand{\stepcard}[5]{%
  \node[stepbox, card=#2, lift] (#1) at (#3,0) {\rule{0pt}{5.6mm}\\[-0.2mm]{\bfseries #4}\\[0.4mm] #5};}
\stepcard{s1}{figGray}{0}{Revision stream}{real edits; simulated\\delays and\\duplicate messages}
\stepcard{s2}{figA}{\dx}{Drop copies and\\sort by edit time}{a late revision goes\\to its edit time}
\stepcard{s3}{figA}{2*\dx}{Find exact\\reverts}{text hash equals that\\of a recent revision}
\stepcard{s4}{figB}{3*\dx}{Hold for $H$}{serve at\\edit time $+\,H$}
\stepcard{s5}{figA}{4*\dx}{Snapshot\\commit}{readers see all of\\an update or none}
\stepcard{s6}{figA}{5*\dx}{Vector index}{chunk validity\\intervals, last $K$\\revisions}
\stepcard{s7}{figGray}{6*\dx}{Reader}{current, or\\as of time $\tau$}
\node[badge=figGray] at (s1.north) [yshift=-3.2mm] {\faGlobe};
\node[badge=figA] at (s2.north) [yshift=-3.2mm] {\faClone};
\node[badge=figA] at (s3.north) [yshift=-3.2mm] {\faFingerprint};
\node[badge=figB] at (s4.north) [yshift=-3.2mm] {\faHourglassHalf};
\node[badge=figA] at (s5.north) [yshift=-3.2mm] {\faLayerGroup};
\node[badge=figA] at (s6.north) [yshift=-3.2mm] {\faDatabase};
\node[badge=figGray] at (s7.north) [yshift=-3.2mm] {\faSearch};
\foreach \a/\b in {s1/s2, s2/s3, s3/s4, s4/s5, s5/s6, s6/s7} \draw[flow] (\a) -- (\b);
\node[card=figGray, text width=2.12cm, minimum height=1.0cm, anchor=north, lift] (arc) at ([yshift=-0.62cm]s6.south)
  {{\faArchive}~{\bfseries Parquet archive}\\[0.6mm] every revision:\\text and vectors};
\draw[flow=figGray, dashed] (s2.south) -- ++(0,-0.24) -| (arc.north);
\node[lab, anchor=north] at ([yshift=-0.27cm]s6.south -| 10.72,0) {every revision\\is archived};
\draw[flow=figGray] (arc.east) -| node[pos=0.25, below, lab] {older history} (s7.south);
\begin{scope}[yshift=-3.05cm]
\begin{scope}[on background layer]
\node[panel, minimum width=10.95cm, minimum height=1.36cm, anchor=west] at (-1.05,-0.08) {};
\end{scope}
\node[anchor=west, font=\sffamily\scriptsize\bfseries, align=left] at (-0.95,-0.12) {Times recorded\\per revision};
\draw[flow=figInk!70] (0.95,-0.12) -- (9.40,-0.12) node[right=0pt, lab, text=figInk] {time};
\foreach \x/\ic/\t/\c in {1.40/\faPen/{edit time $e(r)$}/figGray, 3.95/\faEnvelope/{arrival time $a(r)$}/figGray,
                          6.40/\faMicrochip/{ready time $v(r)$}/figGray, 8.90/\faEye/{served $s(r)$}/figA} {
  \node[badge=\c] at (\x,-0.12) {\ic};
  \node[lab, text=figInk, anchor=north] at (\x,-0.40) {\t};
}
\draw[decorate, decoration={brace, amplitude=2.5pt}, line width=0.5pt, figGray] (1.70,0.16) -- node[above=1.5pt, pill=figGray] {not yet arrived} (3.65,0.16);
\draw[decorate, decoration={brace, amplitude=2.5pt}, line width=0.5pt, figGray] (4.25,0.16) -- node[above=1.5pt, pill=figGray] {in flight} (6.10,0.16);
\draw[decorate, decoration={brace, amplitude=2.5pt}, line width=0.5pt, figB] (6.70,0.16) -- node[above=1.5pt, pill=figB] {held by policy (at most $H$)} (8.60,0.16);
\end{scope}
\end{tikzpicture}
\caption{Top: the update path of \sys. Each step from ``Find exact reverts'' to ``Snapshot commit'' can be removed to measure its effect, and the validity intervals can be replaced by whole revisions. Dashed: every revision is also written to a Parquet archive. Bottom: the times recorded for each revision (Section~\ref{sec:path}); where a probe falls among them decides the cause of a wrong page (Section~\ref{sec:causesdef}).}
\label{fig:design}
\end{figure*}
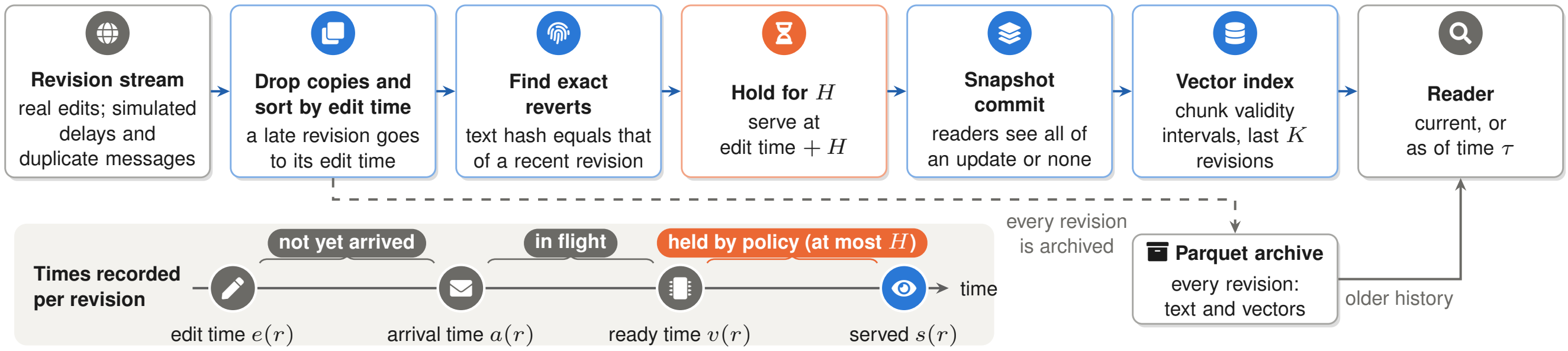

Fig.~\ref{fig:design} shows the update path. Each step is a known idea. We contribute their combination for a chunked vector index and a measurement of what each step gains and costs.

\subsubsection{Drop copies and sort by edit time}
The update path ignores a message whose revision it has already seen and keeps each document's revisions in edit-time order. A late revision goes into the history at its edit time and never replaces a newer one, following the rule of Thomas~\cite{thomas1979majority}.

\subsubsection{Find exact reverts}
A revision is an exact revert when its full-text hash~\cite{kittur2007hesays} equals that of a revision 2 to 16 places before it. The detector then marks the revisions in between, at most 15, as reverted, close to MediaWiki's search depth~\cite{mediawiki_manual_reverts}. It reruns whenever a revision arrives between known ones, so its result equals one run over all revisions seen so far. The update path never serves a reverted revision that it has not served yet, and withdraws one it has already served (\emph{revert retraction}), serving it again if a later arrival shows that it was not reverted after all. Because an exact revert restores an earlier text, a withdrawal shows readers what the revert itself will show.

\subsubsection{Hold for \texorpdfstring{$H$}{H}}
The update path serves a ready revision only after the clock passes $e(r)+H$. A watermark estimates how complete the input is~\cite{akidau2021watermarks}; the hold is instead a fixed delay counted from each revision's edit time. It waits up to $H$ for a revert to arrive, but delays revisions that are never undone by up to $H$. Carlini et al.\ note that vandalism on English Wikipedia is often reverted within minutes but put the average review time to detect it at 2.5 hours~\cite{carlini2024poisoning}, so a hold of minutes catches only the faster reverts. With \emph{risk gating}, the path holds only revisions that Wikipedia's revision data marks as made by an anonymous or temporary user, which we call editors without a registered account.

\subsubsection{Snapshot commit}
Each update gets the next commit number. Readers use the latest published number $S$ and see a chunk only if update $S$ or an earlier one added it and none up to $S$ removed it. An update writes its new chunks with number $S+1$, marks the chunks they replace as removed at $S+1$, and publishes $S+1$ only after the database confirms these writes, so a reader sees all of the update or none of it. This gives atomic visibility~\cite{bailis2016ramp} without needing the database to apply several writes as one transaction, the same write-first, publish-later pattern that Chronos applies to Qdrant~\cite{zhou2026chronos}. The update path deletes replaced chunks once no active reader still uses an older number. Our readers run in the writer's process, so it knows which numbers they use, and one counter orders the commits of all documents.

\subsubsection{Chunk validity intervals}
Most edits change a few paragraphs, so storing every revision in full repeats most chunks. The index instead stores each chunk once for each unbroken run of consecutive revisions that contain it, so a chunk unchanged in revisions 3 to 9 is stored once. Temporal databases call this coalescing: merging records with equal values and adjacent periods~\cite{boehlen1996coalescing}. The run's first and last edit times form the chunk's validity interval, which records valid time~\cite{kulkarni2012temporal}. Time-travel text indexes keep similar intervals over indexing time instead~\cite{staudinger2024timetravel}. Each stored chunk carries commit numbers, which decide what readers may see, and edit times, which decide which revisions it belongs to. A current read selects intervals that have not ended, and an as-of read at $\tau$ selects intervals that contain $\tau$. Adding or withdrawing a revision touches only chunks that differ between it and its neighbors. An archive of Parquet files~\cite{parquet_docs}, a compact column-oriented format, stores every revision with its text and vectors. The index keeps only the intervals of the last $K$ revisions, the \emph{hot window}. Older as-of reads go to the archive, which also rebuilds the index after a crash.

\subsubsection{Embedding reuse}
If a chunk with the same hash was embedded before, the update path reuses its stored vector, as storage systems keyed by content hash avoid resending unchanged data~\cite{muthitacharoen2001lbfs}. Every policy we compare does this.

\section{Experimental Setup}
\label{sec:setup}
We use two data sets. Real Wikipedia histories (Benchmark~B in our code) give the main results. A small question set (Benchmark~A), with edits seconds apart, stresses delivery order and shows how wrong pages change answers.

\subsection{Data}
\label{sec:data}
\subsubsection{Wikipedia histories}
For each of \BArticles\ English Wikipedia articles, we fetched its most recent revisions made between 1~July 2021 and 30~September 2026, up to \BMaxRevs\ per article, with full text and metadata. We drew most articles, in a random order fixed in advance, from Wikipedia's list of core (``level-4 vital'') articles, and took \BLegacyArticles\ from an earlier version of this study. As declared before fetching, we kept articles with at least 20 revisions in the window, which removed one. Of the \BFetched\ revisions fetched, we dropped \BHidden\ whose text was hidden, which leaves \BRevisions. For every one of them, the hash that Wikipedia returns equals our own SHA-1 hash of the text. We converted Wikipedia's markup to plain text section by section and packed paragraphs into chunks of about 500 characters, splitting long paragraphs at sentence ends. This gives \BRawGB\,GB of markup and \BChunkInstances\ chunks counting repeats, of which only \BUniqueChunks\ are distinct within their article. The detector of Section~\ref{sec:design} finds the reverts. Against MediaWiki's \texttt{mw-reverted} tags, its precision is \DetPrecision\% (the share of its marked revisions that MediaWiki also tags) and its recall \DetRecall\% (the share of tagged revisions it finds).

To see how cost grows with size, we replay \emph{tiers}. A tier of $X$\,GB is the first $X$\,GB of markup in edit-time order across all articles, with reverts labeled by running the detector on that tier, so tiers are periods as well as sizes. The 1\,GB tier runs from \BWindowStart\ to \BTierEndOne\ and the 10\,GB tier to \BTierEndTen. Heavily edited articles, whose \BMaxRevs\ most recent revisions start later, appear only in larger tiers. Every policy (Section~\ref{sec:policies}) runs on the 0.25\,GB tier, one at a time, and every policy except Full history (whole revisions) on the 1\,GB tier. Document guard, Full history and \sys\ also run on 3 and 10\,GB tiers, in parallel on separate Qdrant servers, so we report their vectors but not their speed. Commit-time travel keeps vectors for nearly every revision and ran only on the two small tiers.

\subsubsection{Question set}
We use 20 short fact timelines, one per topic, with \AQRevisions\ revisions in total. Each timeline is one document whose revisions change one hand-written fact over time, such as the planned launch dates of a space mission. In 17 timelines, two of the six chunks of each revision copy the opening section of the matching Wikipedia article; in the other three, that section was missing or short, and these chunks are hand-written too. Five timelines contain a vandal edit that is reverted exactly five seconds later, and seven contain a revision that drops two chunks, so that policies that overwrite chunk positions leave old chunks behind. Each probe also asks for the current value of the fact, and \AQAsOf\ further questions ask for its value at a given time. This set is a stress test, so its results do not estimate accuracy on natural questions (Section~\ref{sec:qa}).

\subsection{Delivery model}
\label{sec:delivery}
Edit histories record when each edit was made but not when an indexing pipeline would have received it, so we simulate delays and duplicates. We fixed the settings before the main runs, without measuring a real pipeline. Every message takes 50 to 300\,ms. With probability 0.25 it is also delayed by a log-normal amount (standard deviation of its logarithm 0.65) whose median is \BDelayMedian\,s on the Wikipedia histories and 95\,s on the question set. With probability 0.15 a second copy arrives 35 to 140\,s later. Embedding takes 0.02\,s per chunk on the histories and 0.12\,s on the question set. With probability 0.28 a whole revision waits an extra random delay (mean 18\,s), and each chunk waits with probability 0.30 (mean 15\,s). For a given random seed, every policy sees the same messages. A stress setting raises the median extra delay to 10 minutes.

\subsection{Update policies}
\label{sec:policies}
The first two policies write chunk by chunk. \emph{Slot overwrite} gives each document fixed storage positions, or slots, and writes chunk $i$ into slot $i$ as soon as its embedding is ready. \emph{Slot latest-wins} also keeps, for each slot, only the chunk with the newest edit time. Neither clears slots that a shorter revision no longer uses; they are simple baselines that show what per-chunk writes do. The next two remove each document's old chunks. \emph{Incremental indexing} follows LangChain's incremental mode~\cite{langchain_index_api_ref}: chunk identifiers come from content hashes, and for each revision, in the order revisions become ready, it inserts new chunks and then deletes the document's other chunks. \emph{Document guard} ignores any revision that is not newer than the one it holds, and for a newer revision deletes the document's chunks and inserts the new ones. The last three keep history. \emph{Commit-time travel} is Document guard plus old chunks tagged with commit numbers, so that it can answer what the index held at a time. \emph{Full history} keeps every revision as chunk validity intervals, with revert retraction and snapshot commits but no hold and no hot window. \emph{\sys} adds a hold and a hot window of $K$=2 revisions. Its hold is $H$=\BHoldbackMin\,min on the Wikipedia histories and $H$=10\,s on the question set, twice the gap between each vandal edit and its revert. Document guard, Full history and \sys\ also write the archive. As a storage baseline, \emph{Full history (whole revisions)} stores each revision's chunks in full.

\subsection{Probes, answers and statistics}
\label{sec:probes}
The replay is single-threaded. A probe at time $t$ runs after every message and hold up to $t$ has been processed, and each read first waits until the database has applied all earlier writes. Probes therefore never see a partly applied update, and the torn pages they report are chunks of different revisions left side by side. Section~\ref{sec:concurrent} tests partly applied updates. For the slot policies we merge writes to one slot between two probes; probes see the same state either way. On the Wikipedia histories, each article gets 10 current probes at random times and one probe just after each of up to 10 sampled undone edits becomes ready. A final probe runs after every hold has ended, together with 5 as-of probes at random past times. On the question set, we probe every document after each revision becomes ready, between consecutive revisions, every 5\,s for 30\,s after each vandal edit, and once at the end.

On the question set we give the top 4 chunks for each question, its \emph{context}, to three answer models. Flan-T5-small~\cite{chung2024flan} and Qwen2.5-1.5B-Instruct~\cite{qwen2024qwen25} always pick the most likely next word, and DistilBERT fine-tuned on SQuAD~\cite{sanh2019distilbert,rajpurkar2016squad} picks an answer span from the context. An answer is correct when its word overlap (token F1) with the correct fact is at least 0.5 and higher than with any other fact of that document. The correct fact comes from $r^\star$ (Section~\ref{sec:causesdef}) for current questions and from the as-of target otherwise. We score answers from torn contexts like any other.

The paraphrase-MiniLM-L6-v2 sentence encoder~\cite{reimers2019sbert,hf_paraphrase_minilm} turns each chunk into 384 numbers on one GPU, and a Qdrant~1.19.2 vector database~\cite{qdrant_docs} with default settings stores them. Probes list a document's chunks with a filter and do no vector search. For questions, Qdrant scores every chunk of the document, so the search is exact; it builds its approximate search graph~\cite{malkov2020hnsw} only for large blocks of data. On the Wikipedia histories, each run starts with a freshly restarted Qdrant server. The machine has a 12-core Intel i7-12700KF processor, 48\,GB of memory and an Nvidia RTX~3080~Ti GPU, and Qdrant runs in a Docker container with a 23.4\,GB memory limit. Uncertainty is a 95\% bootstrap interval over documents (10{,}000 resamples), because seeds change only the simulated delivery. Paired tests compare policies document by document (Wilcoxon signed-rank, Holm-corrected).

\emph{Plan and deviations.} We fixed settings, hypotheses and statistics in a file committed before the main runs. After committing it, we completed the interval layout and the rule that traces an exposed page to its revert. A host memory shortage stopped the first 1\,GB run, which we repeated. Memory also limited later runs, so the storage baseline ran only on the 0.25\,GB tier and larger tiers ran fewer policies, in parallel. We report the planned exposure-time and delay measures (Section~\ref{sec:holdback}), because the share of undone revisions served, on its own, overstates what a hold achieves. The planned equivalence check between \sys\ and Full history fails on the question set, where \sys\ is \AEqGap\ points less often exact (95\% interval \AEqGapLo\ to \AEqGapHi) because it holds revisions. The concurrency test (Section~\ref{sec:concurrent}) found a defect: a delayed delete could remove a chunk restored under its old identifier. We fixed it and reran \sys\ there; single-threaded replays never delay deletes. The repository lists every change with its reason.

\section{Results}
\label{sec:results}
We ask, in turn, how often readers see wrong pages and whether the errors last, what causes them, how long to hold new revisions, what readers see during a write, what history costs, and whether wrong pages change answers.

\begin{table*}[t]
\centering
\caption{Real Wikipedia histories, \BTierGB\,GB tier (\BWindowStart\ to \BTierEndOne, delivery seed 0)}
\label{tab:benchB}
\begin{threeparttable}
\footnotesize\setlength{\tabcolsep}{3.0pt}
\begin{tabular}{@{}lrrrrrrrrrr@{}}
\toprule
 & \multicolumn{5}{c}{Random-time probes (\%)} & Undone shown & Final & As-of & Undone ever & Stored \\
\cmidrule(lr){2-6}
Policy & Exact & Torn & Stale & Exposed & Missing & 1\,s after (\%) & exact (\%) & exact (\%) & served (\%) & vectors \\
\midrule
Slot overwrite & 84.3 {\scriptsize[81,87]} & 10.2 & 0.4 & 5.1 & 0.0 & 66.5 & 75.3 & 4.2 & -- & 30{,}627 \\
Slot latest-wins & 87.2 {\scriptsize[84,90]} & 9.7 & 0.0 & 3.1 & 0.0 & 61.0 & 78.1 & 5.1 & -- & 30{,}627 \\
Incremental indexing & 96.2 {\scriptsize[95,97]} & 0.0 & 0.8 & 3.0 & 0.0 & 74.9 & 97.5 & 5.2 & 100.0 & 29{,}191 \\
Document guard & 99.4 {\scriptsize[99,100]} & 0.0 & 0.0 & 0.6 & 0.0 & 67.3 & 100.0 & 6.1 & 88.1 & 29{,}191 \\
Commit-time travel & 99.4 {\scriptsize[99,100]} & 0.0 & 0.0 & 0.6 & 0.0 & 67.3 & 100.0 & 99.1 & 88.1 & 1{,}485{,}062 \\
Full history & 99.4 {\scriptsize[99,100]} & 0.0 & 0.0 & 0.6 & 0.0 & 67.3 & 100.0 & 100.0 & 88.1 & 44{,}613 \\
\textbf{ChronoStream-RAG} & 99.3 {\scriptsize[99,100]} & 0.0 & 0.0 & 0.6 & 0.1 & 4.8 & 100.0 & 100.0 & 46.0 & 29{,}504 \\
\bottomrule
\end{tabular}

\begin{tablenotes}[flushleft]\footnotesize
\item Means of per-article means. Brackets in the Exact column give 95\% bootstrap intervals over articles. No probe was in the other state. Undone shown 1\,s after: share of probes taken one second after a later-undone revision became ready that show it. Final exact: one probe after all messages and holds. As-of exact: probes for a past time. Undone ever served: share of all later-undone revisions served at some point (pooled, not per article). A dash marks a policy that keeps no record of which revision it serves.
\end{tablenotes}
\end{threeparttable}
\end{table*}

\begin{table*}[t]
\centering
\caption{Question set (20 timelines, \ASeeds\ delivery seeds, Section~\ref{sec:qa})}
\label{tab:benchA}
\begin{threeparttable}
\footnotesize\setlength{\tabcolsep}{3.6pt}
\begin{tabular}{@{}lrrrrrrrrrr@{}}
\toprule
 & \multicolumn{6}{c}{Current probes (\%)} & As-of & \multicolumn{2}{c}{Correct (\%)} & Stored \\
\cmidrule(lr){2-7}\cmidrule(lr){9-10}
Policy & Exact & Torn & Stale & Exposed & Missing & Other & exact (\%) & current & as-of & vectors \\
\midrule
Slot overwrite & 48.1 {\scriptsize[43,54]} & 26.7 & 13.9 & 7.7 & 0.0 & 3.6 & 22.0 & 60.3 & 31.7 & 120 \\
Slot latest-wins & 67.8 {\scriptsize[59,76]} & 21.9 & 0.0 & 4.7 & 0.0 & 5.6 & 18.8 & 74.5 & 29.2 & 120 \\
Incremental indexing & 75.5 {\scriptsize[72,78]} & 0.0 & 20.8 & 3.7 & 0.0 & 0.0 & 27.4 & 51.2 & 29.4 & 114 \\
Document guard & 97.1 {\scriptsize[94,99]} & 0.0 & 0.0 & 2.9 & 0.0 & 0.0 & 25.9 & 68.2 & 23.4 & 106 \\
Commit-time travel & 97.1 {\scriptsize[94,99]} & 0.0 & 0.0 & 2.9 & 0.0 & 0.0 & 26.7 & 68.2 & 31.7 & 353 \\
Full history & 97.1 {\scriptsize[94,99]} & 0.0 & 0.0 & 2.9 & 0.0 & 0.0 & 100.0 & 68.2 & 96.2 & 287 \\
\textbf{ChronoStream-RAG} & 86.1 {\scriptsize[84,88]} & 0.0 & 6.5 & 2.7 & 4.8 & 0.0 & 100.0 & 58.0 & 96.2 & 186 \\
\bottomrule
\end{tabular}

\begin{tablenotes}[flushleft]\footnotesize
\item Means of per-timeline means. Brackets in the Exact column give 95\% bootstrap intervals over timelines. Correct: answers of Qwen2.5-1.5B scored as correct, for current and as-of questions. Stored vectors at the end of the run.
\end{tablenotes}
\end{threeparttable}
\end{table*}

\subsection{Index states on real histories}
\label{sec:states}
Applying whole revisions in edit order gives the exact current page at almost every random time, and the torn and stale pages of other policies persist. Table~\ref{tab:benchB} reports the \BTierGB\,GB tier: \BTierRevisions\ revisions of \BTierArticles\ articles, \BTierReverted\ of them later undone. Real edits to one article are usually far apart, so only \BTierInversion\% of consecutive revisions become ready out of order, and random probe times rarely fall close to an edit. At those times, the policies that replace a whole revision at once are exact in \BExactWholeMin\% to \BExactWholeMax\% of probes, and nearly all their remaining probes, \BExposedRandomdocguard\%, show a later-undone revision. The slot policies show a torn page in \BTornoverwrite\% and \BTornchunklww\% of these probes. Incremental indexing shows an older revision in \BStaleincremental\%, too few for the planned test to separate it from Document guard (\BPStale). After all messages and holds, Slot overwrite is exact for \BFinaloverwrite\% of probes, Slot latest-wins for \BFinalchunklww\% and Incremental indexing for \BFinalincremental\%, while every policy that applies whole revisions in edit-time order is exact for all of them.

A hold matters just after a later-undone revision becomes ready: one second later, Document guard, Commit-time travel and Full history show it in \BExposedAfterdocguard\% of probes and \sys\ in \BExposedAfterproposed\%. These probes fall inside the hold by design; Section~\ref{sec:holdback} covers the whole history. The cost falls on every revision: \sys\ serves revisions that are never undone after a median delay of \BLagMedianSproposed\,s. Removing one method of \sys\ at a time shows what each does. It serves \BServedproposed\% of the undone revisions, \BServedproposednoholdback\% without the hold, like Full history, and \BServedproposednorevert\% without revert detection. Risk gating with a one-hour hold also serves \BServedproposedriskgated\%, but shows the undone revision in \BExposedAfterproposedriskgated\% of the probes taken 1\,s after. Without snapshot commits, every measure stays the same in these single-threaded replays. Section~\ref{sec:holdback} uses all revisions and no vector index, so its shares differ.

On as-of probes, policies that keep only the current page are exact on at most \BAsOfCurrentOnlyMax\%. Commit-time travel reaches \BAsOftxtravel\%, because on real histories the index usually catches up long before the next edit, and the planned test does not separate it from Full history (\BPAsOf). Full history and \sys\ are exact on every as-of probe once all messages are processed, as their design guarantees; the measured question is their storage cost (Section~\ref{sec:cost}). \sys\ answers \BColdShareproposed\% of these reads from the Parquet archive.

The stress setting raises the share of revisions ready out of order to \RStressInversion\%. Slot overwrite then shows a torn page in \RStressTornoverwrite\% of random probes and Incremental indexing an older revision in \RStressStaleincremental\%, while Document guard stays exact in \RStressExactdocguard\%. Across \RSeeds\ delivery seeds, Slot overwrite ends exact for \RSeedRangeFinaloverwrite\% of probes and Document guard shows an undone revision in \RSeedRangeExposedAfterdocguard\% of the probes taken just after one becomes ready.

\subsection{Causes of wrong states}
\label{sec:causes}
\begin{figure}[t]
\centering
\pgfplotstableread[col sep=comma]{figures/data/attribution.csv}\atttable
\newcommand{\causetotals}[1]{\pgfplotsinvokeforeach{0,...,6}{%
  \pgfplotstablegetelem{##1}{#1}\of\atttable
  \edef\causetmp{\noexpand\node[font=\noexpand\sffamily\noexpand\scriptsize, text=figInk, anchor=west, inner sep=1.2pt]
    at (axis cs:\pgfplotsretval,##1) {\noexpand\pgfmathprintnumber[fixed,precision=1,zerofill]{\pgfplotsretval}};}%
  \causetmp}}
\begin{tikzpicture}[figfont]
\begin{groupplot}[
  group style={group size=2 by 1, horizontal sep=0.55cm, yticklabels at=edge left},
  xbar stacked, /pgf/bar width=4.6pt, xmin=0,
  scale only axis, width=2.4cm, height=2.35cm,
  y dir=reverse, ytick=data, yticklabels from table={\atttable}{label}, enlarge y limits={abs=0.6},
  label style={font=\sffamily\scriptsize}, tick label style={font=\sffamily\scriptsize},
  xlabel={Wrong probes (\%)}, xlabel style={yshift=3pt},
  /pgf/number format/assume math mode=true,
  axis lines*=left, axis line style={figGray, line width=0.5pt}, tick style={figGray},
  ytick style={draw=none}, xmajorgrids, major grid style={figGray!18, line width=0.4pt}, clip=false,
  title style={font=\sffamily\scriptsize\bfseries, anchor=south west, at={(0,1)}, align=left,
               text width=2.9cm, inner xsep=0pt, yshift=1pt}]
\nextgroupplot[xmax=20, xtick={0,10,20}, title={(a) At random times},
  legend to name=causelegend, legend columns=4,
  legend style={draw=none, font=\sffamily\scriptsize, /tikz/every even column/.append style={column sep=5pt}},
  legend image code/.code={\draw[#1, draw=none] (0cm,-0.08cm) rectangle (0.22cm,0.08cm);}]
\addplot[fill=figGray!30, draw=white, line width=0.3pt] table[x=not_arrived_r, y expr=\coordindex] {\atttable};
\addlegendentry{not yet arrived}
\addplot[fill=figInk!72, draw=white, line width=0.3pt] table[x=in_flight_r, y expr=\coordindex] {\atttable};
\addlegendentry{in flight}
\addplot[fill=figB, draw=white, line width=0.3pt] table[x=held_r, y expr=\coordindex] {\atttable};
\addlegendentry{held by policy}
\addplot[fill=figBad, draw=white, line width=0.3pt, postaction={pattern=north east lines, pattern color=white}]
  table[x=index_error_r, y expr=\coordindex] {\atttable};
\addlegendentry{index error}
\causetotals{wrong_r}
\nextgroupplot[xmax=100, xtick={0,50,100}, title={(b) 1\,s after a later-undone\\revision is ready}]
\addplot[fill=figGray!30, draw=white, line width=0.3pt] table[x=not_arrived_e, y expr=\coordindex] {\atttable};
\addplot[fill=figInk!72, draw=white, line width=0.3pt] table[x=in_flight_e, y expr=\coordindex] {\atttable};
\addplot[fill=figB, draw=white, line width=0.3pt] table[x=held_e, y expr=\coordindex] {\atttable};
\addplot[fill=figBad, draw=white, line width=0.3pt, postaction={pattern=north east lines, pattern color=white}]
  table[x=index_error_e, y expr=\coordindex] {\atttable};
\causetotals{wrong_e}
\end{groupplot}
\node[anchor=north] at ([yshift=-0.05cm]current bounding box.south) {\pgfplotslegendfromname{causelegend}};
\end{tikzpicture}
\caption{Causes of wrong current probes, \BTierGB\,GB tier, seed~0 (Section~\ref{sec:causesdef}). A probe is wrong when its page is not $r^\star$. The number at each bar's end is the share of wrong probes; it counts every wrong state, so in (b) it can exceed Table~\ref{tab:benchB}'s undone column.}
\label{fig:attribution}
\end{figure}
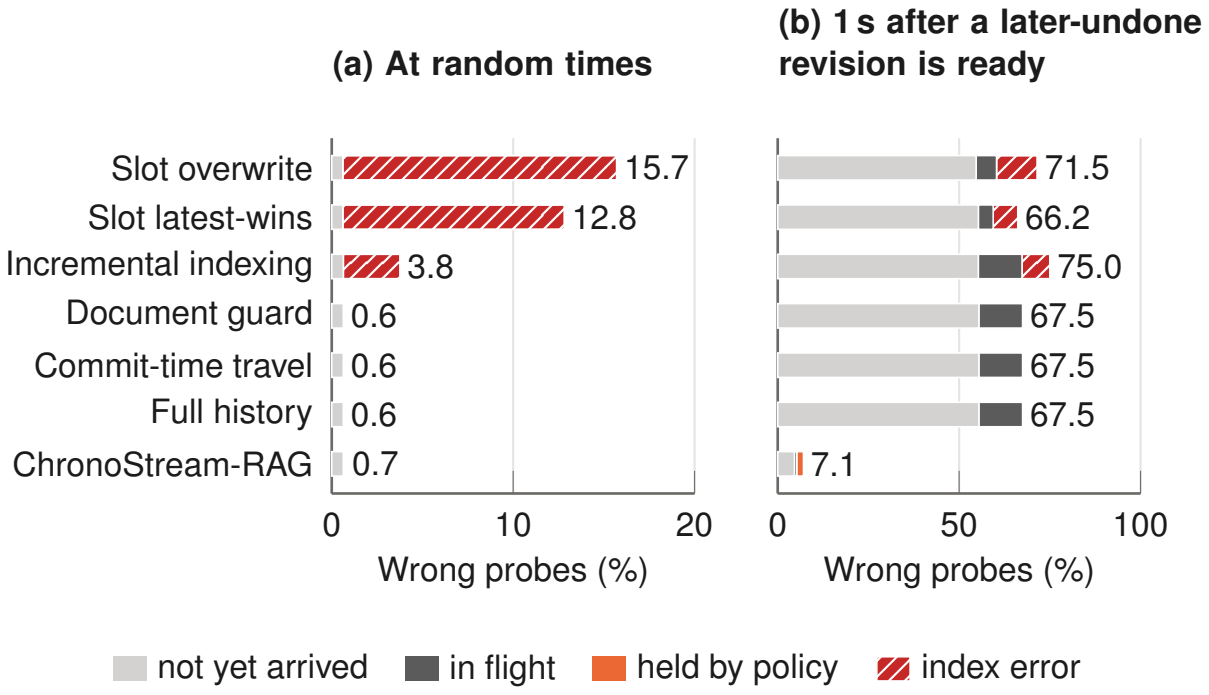

Fig.~\ref{fig:attribution} splits the wrong current probes by cause. At random times, the slot policies and Incremental indexing make index errors, wrong pages although the right revision was ready and not held, in \BCauseIdxoverwrite\%, \BCauseIdxchunklww\% and \BCauseIdxincremental\% of probes. Document guard, Commit-time travel and Full history make none; their few wrong probes show a later-undone revision whose revert was not yet made or arrived. \sys\ adds \BCauseHeldproposed\% held by policy. Just after a later-undone revision becomes ready, every policy without a hold is wrong in most probes (Fig.~\ref{fig:attribution}b). For Document guard, \BCauseNotArrEdocguard\ points come from a revert that had not been made or had not arrived, which no ordering rule can avoid, and \BCauseInFlightEdocguard\ points from a revert whose chunks were still being embedded. Acting on the revert's text hash as soon as its message arrives could avoid most of the latter, because a revert restores chunks embedded before; our delivery model also overstates this wait (Section~\ref{sec:limitations}).

\subsection{Choosing the hold time}
\label{sec:holdback}
The value of a hold depends on how fast reverts come. Our detector marks \DetReverted\ (\RevertedShare\%) of the \BRevisions\ revisions as later undone. The median time from an edit to the edit that undoes it is \RevertMedianMin\ minutes, in the same range as the 2011 medians of Section~\ref{sec:reverts}~\cite{geiger2013levee}. Of all reverts, \RevertWithinTenMin\% come within 10 minutes and \RevertWithinDay\% within a day. Editors without a registered account make \RiskyAll\% of all revisions but \RiskyReverted\% of undone ones, and their edits are undone sooner (median \RevertMedianRiskyMin\ against \RevertMedianOtherMin\ minutes).

\begin{figure}[t]
\centering
\input{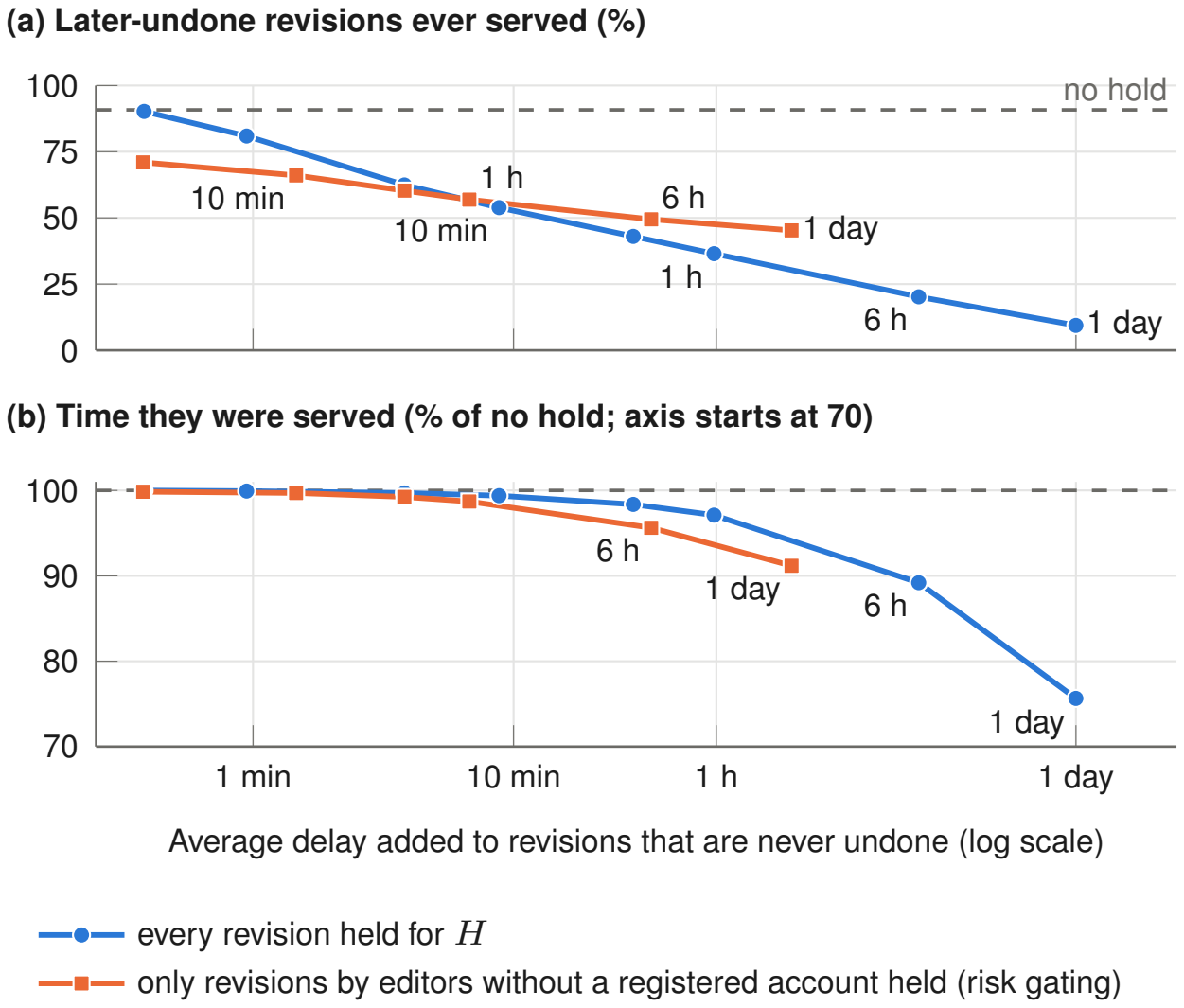}
\newcommand{\ancUa}[1]{\ifnum#1=86400 west\else north east\fi}
\newcommand{\ancGa}[1]{\ifnum#1=600 north east\else\ifnum#1=86400 west\else south west\fi\fi}
\newcommand{\showlong}[2]{\ifnum#1<21600 \else#2\fi}
\tikzset{hlab/.style={font=\sffamily\scriptsize, text=figInk, inner sep=1.6pt}}
\begin{tikzpicture}[figfont]
\begin{axis}[
  scale only axis, width=7.55cm, height=1.85cm,
  xmode=log, xmin=0.25, xmax=3500, xtick={1,10,60,1440},
  label style={font=\sffamily\scriptsize}, tick label style={font=\sffamily\scriptsize},
  title style={font=\sffamily\scriptsize\bfseries, anchor=south west, at={(0,1)}, xshift=-0.75cm},
  /pgf/number format/assume math mode=true,
  axis lines*=left, axis line style={figGray, line width=0.5pt}, tick style={figGray},
  grid=major, major grid style={figGray!18, line width=0.4pt},
  every axis plot/.append style={line width=1.1pt}, clip=false,
  name=ha, xticklabels={}, ymin=0, ymax=100, ytick={0,25,50,75,100},
  title={(a) Later-undone revisions ever served (\%)},
  legend to name=holdlegend, legend columns=1,
  legend style={draw=none, font=\sffamily\scriptsize, cells={anchor=west}}]
\addplot[figGray, dashed, line width=0.7pt, forget plot] coordinates {(0.25,\HoldBase) (3500,\HoldBase)};
\node[hlab, text=figGray, anchor=south east] at (axis cs:3500,\HoldBase) {no hold};
\addplot[figA, mark=*, mark size=1.7pt, mark options={fill=figA, draw=white, line width=0.4pt}]
  table[x=delay_min, y=share, col sep=comma] {figures/data/holdback_uniform.csv};
\addlegendentry{every revision held for $H$}
\addplot[figB, mark=square*, mark size=1.6pt, mark options={fill=figB, draw=white, line width=0.4pt}]
  table[x=delay_min, y=share, col sep=comma] {figures/data/holdback_gated.csv};
\addlegendentry{only revisions by editors without a registered account held (risk gating)}
\addplot[only marks, mark=none, nodes near coords, point meta=explicit symbolic,
  visualization depends on={value \thisrow{holdback_s} \as \hs},
  every node near coord/.append style={hlab, anchor=\ancUa{\hs}}]
  table[x=delay_min, y=share, meta=label, col sep=comma] {figures/data/holdback_uniform.csv};
\addplot[only marks, mark=none, nodes near coords, point meta=explicit symbolic,
  visualization depends on={value \thisrow{holdback_s} \as \hs},
  every node near coord/.append style={hlab, anchor=\ancGa{\hs}}]
  table[x=delay_min, y=share, meta=label, col sep=comma] {figures/data/holdback_gated.csv};
\end{axis}
\begin{axis}[
  scale only axis, width=7.55cm, height=1.85cm,
  xmode=log, xmin=0.25, xmax=3500, xtick={1,10,60,1440},
  label style={font=\sffamily\scriptsize}, tick label style={font=\sffamily\scriptsize},
  title style={font=\sffamily\scriptsize\bfseries, anchor=south west, at={(0,1)}, xshift=-0.75cm},
  /pgf/number format/assume math mode=true,
  axis lines*=left, axis line style={figGray, line width=0.5pt}, tick style={figGray},
  grid=major, major grid style={figGray!18, line width=0.4pt},
  every axis plot/.append style={line width=1.1pt}, clip=false,
  at={(ha.south west)}, anchor=north west, yshift=-0.92cm,
  xticklabels={1 min,10 min,1 h,1 day}, ymin=70, ymax=101, ytick={70,80,90,100},
  title={(b) Time they were served (\% of no hold; axis starts at 70)},
  xlabel={Average delay added to revisions that are never undone (log scale)}]
\addplot[figGray, dashed, line width=0.7pt, forget plot] coordinates {(0.25,100) (3500,100)};
\addplot[figA, mark=*, mark size=1.7pt, mark options={fill=figA, draw=white, line width=0.4pt}]
  table[x=delay_min, y=exp_pct, col sep=comma] {figures/data/holdback_uniform.csv};
\addplot[figB, mark=square*, mark size=1.6pt, mark options={fill=figB, draw=white, line width=0.4pt}]
  table[x=delay_min, y=exp_pct, col sep=comma] {figures/data/holdback_gated.csv};
\addplot[only marks, mark=none, nodes near coords={\showlong{\hs}{\pgfplotspointmeta}}, point meta=explicit symbolic,
  visualization depends on={value \thisrow{holdback_s} \as \hs},
  every node near coord/.append style={hlab, anchor=north east}]
  table[x=delay_min, y=exp_pct, meta=label, col sep=comma] {figures/data/holdback_uniform.csv};
\addplot[only marks, mark=none, nodes near coords={\showlong{\hs}{\pgfplotspointmeta}}, point meta=explicit symbolic,
  visualization depends on={value \thisrow{holdback_s} \as \hs},
  every node near coord/.append style={hlab, anchor=north east}]
  table[x=delay_min, y=exp_pct, meta=label, col sep=comma] {figures/data/holdback_gated.csv};
\end{axis}
\node[anchor=north] at ([yshift=-0.05cm]current bounding box.south) {\pgfplotslegendfromname{holdlegend}};
\end{tikzpicture}
\caption{Holding revisions before serving them, on all \BRevisions\ revisions, with the rules of \sys\ replayed without a vector index (mean of \HoldSeeds\ seeds). Labels give the hold time $H$.}
\label{fig:holdback}
\end{figure}

For Fig.~\ref{fig:holdback}, we replay all revisions through the rules of \sys\ without a vector index. With no hold, \HoldNone\% of undone revisions are served at some point; the rest are undone before they become ready. A 10-minute hold lowers this share to \HoldTenMin\% and delays the revisions that are never undone by \HoldTenMinDelay\ minutes on average. One hour gives \HoldOneHour\% and one day \HoldOneDay\%. The total time for which undone revisions are served, their \emph{exposure time} (Fig.~\ref{fig:holdback}b), falls far less. Compared with no hold, a 10-minute hold leaves \HoldTenMinExpPct\% of it, one hour \HoldOneHourExpPct\% and one day \HoldOneDayExpPct\%. Revisions undone within an hour are \XFastRevisionShare\% of the undone revisions, but those undone later account for \XSlowExposureShare\% of the exposure time. A one-hour hold removes all but \XOneHourFastExp\% of the fast group's exposure time and leaves \XOneHourSlowExp\% of the slow group's. A hold of minutes therefore removes many short exposures but almost none of the exposure time.

Here, risk gating with a one-hour hold serves \GatedOneHour\% of undone revisions at an average delay of \GatedOneHourDelay\ minutes, and the median revision is not delayed. At the same average delay, risk gating serves about as many undone revisions as a uniform hold, and it cannot go much below the share made by registered editors, whose revisions are never held. Risk gating changes only which revisions wait.

Two checks qualify these numbers. A 10-minute hold with no revert detection, which instead skips a held revision once a newer one has arrived, serves even fewer undone revisions (\XSupTenMinServed\% against \XTenMinServed\%), because it hides every revision replaced during its hold. With neither rule, a hold serves them all (\XNoDetTenMinServed\%). Revert detection is needed mainly to withdraw undone revisions already served and to keep them out of as-of answers. Scored against MediaWiki's own tags instead of our detector, a 10-minute hold lowers the share served from \XNoneTagServed\% to \XTenMinTagServed\%, close to the values with our labels.

\subsection{Readers during a write}
\label{sec:concurrent}
With snapshot commits, concurrent readers saw no torn or missing page. We replay the \CTierGB\,GB tier as fast as possible, beside other experiments, while \CReaders\ reader threads repeatedly read the current page of the documents written most recently. The history policies run without a hold here, because a hold does not change what a read can see of an applied update. Incremental indexing shows a torn page in \CTornPctincremental\% of \CReadsincremental\ reads, because readers see new chunks before the old ones are deleted. Document guard, which deletes before it inserts, shows a missing page in \CMissingPctdocguard\% of \CReadsdocguard\ reads. \sys\ without snapshot commit shows a torn page in \CTornPctproposedinplacecommit\% of \CReadsproposedinplacecommit\ reads, and with snapshot commit no torn or missing page in \CReadsproposed\ reads.

\subsection{Cost of keeping history}
\label{sec:cost}
Validity intervals store a full history in far fewer vectors than whole revisions. All policies compute about the same number of embeddings (\BEncodedproposed\ for \sys\ on the \BTierGB\,GB tier, for \BTierChunkInstances\ chunks counting repeats), because a chunk whose hash was seen before reuses its vector. On the 0.25\,GB tier, Full history with whole revisions stores \STQuarterfullhistoryperrevisionPoints\ vectors and with validity intervals \STQuarterfullhistoryPoints. On the \BTierGB\,GB tier, Commit-time travel, which also stores whole revisions, keeps \BPointstxtravel\ vectors in the index, Full history \BPointsfullhistory\ and Document guard, which keeps only current pages, \BPointsdocguard. The hot window brings \sys\ to \BPointsproposed. Older history then lives only in the Parquet archive, \BArchiveMBproposed\,MB on disk, which Document guard also writes (\BArchiveMBdocguard\,MB). From 1 to 10\,GB, the vectors in the index grow from \STOnefullhistoryPoints\ to \STTenfullhistoryPoints\ for Full history, from \STOneproposedPoints\ to \STTenproposedPoints\ for \sys\ and from \STOnedocguardPoints\ to \STTendocguardPoints\ for Document guard. The main speed cost is the snapshot commit, which marks replaced chunks and waits until the database has applied each update before publishing it. It lowers indexing speed from \SnapRevsPerSOff\ to \SnapRevsPerSOn\ revisions per second on the \SnapTierGB\,GB tier, where both variants ran in the same sequential replay with no other experiment running. Rebuilding the current index of \sys\ from the archive, as after a crash, takes \BRecoveryproposed\,s.

\subsection{Effect of wrong pages on answers}
\label{sec:qa}
The question set stresses delivery order and shows that wrong pages change answers. Its edits are seconds apart, so \AInversion\% of consecutive revisions of a document become ready out of order, against \BTierInversion\% on the real histories. Slot overwrite and Slot latest-wins show a torn page in \ATornoverwrite\% and \ATornchunklww\% of current probes (Table~\ref{tab:benchA}). Incremental indexing shows an older revision in \AStaleincremental\% (\APStale\ against Document guard), and each of the \AVandalDocs\ vandal edits became the current page at some point. Document guard, Commit-time travel and Full history are exact in \AExactdocguard\% of current probes; their remaining probes show a vandal edit before its revert was ready.

On this set, the 10\,s hold costs more than it gains. \sys\ is exact in \AExactproposed\% of current probes. Its stale (\AStaleproposed\%) and missing (\AMissingproposed\%) probes fall inside the hold. Its exposed probes (\AExposedproposed\%) are barely fewer than without the hold (\AExposedproposednoholdback\%), because a vandal edit is often ready only after its hold has passed. The hold lowers Qwen2.5-1.5B's accuracy on current questions from \AQwenCurdocguard\% with Document guard to \AQwenCurproposed\%; without the hold, \sys\ matches Document guard. On as-of probes, policies that keep only the current page are exact on at most \AAsOfCurrentOnlyMax\%, Commit-time travel on \AAsOftxtravel\%, and Full history and \sys\ on all of them (\APAsOf). Without revert detection, \sys\ falls to \AAsOfproposednorevert\%, because vandal edits then answer questions about the time before their revert.

With a clean context, one that holds only chunks of $r^\star$, Qwen2.5-1.5B answers \AccQwenClean\% of questions correctly (95\% interval \AccQwenCleanLo--\AccQwenCleanHi). It answers \AccQwenTorn\% on a torn context (\AccQwenTornLo--\AccQwenTornHi), \AccQwenOther\% on a context that shows one different revision, and \AccQwenExposed\% on an exposed context, where \VandalQwen\% of its answers repeat the vandal text. The two smaller models show the same pattern (in the same order, Flan-T5-small: \AccFlanClean\%, \AccFlanTorn\%, \AccFlanOther\%, \AccFlanExposed\%; DistilBERT: \AccBertClean\%, \AccBertTorn\%, \AccBertOther\%, \AccBertExposed\%). The drop from clean to torn contexts holds after Holm correction (\APTorn). Exposed contexts occur in only \AExposedDocs\ timelines, too few for the test to reach $p<0.05$ (\APExposed). Qwen2.5-1.5B answers \AQwenCurchunklww\% of current questions correctly with Slot latest-wins, against \AQwenCurdocguard\% with Document guard, likely because per-chunk writes show the new fact before its whole revision is ready. A torn page can still answer a single-fact question.

\section{Limitations}
\label{sec:limitations}
Our delivery is simulated. The revision text, edit times, editor account types and revert tags in the Wikipedia histories are real, but the delays and duplicate messages are not (Section~\ref{sec:delivery}), so failure rates depend on the chosen delays; the stress setting and three seeds show how much. The delivery model charges embedding time even for reused vectors, which overstates how long a revert stays in flight. The hand-written question set shows that wrong pages change answers but cannot show how often real users would notice. Reads are restricted to one document, so we measure index state and leave out ranking across documents.

Our labels have known gaps. The revert detector recognizes only exact restorations of a revision 2 to 16 places back. It misses partial reverts~\cite{flock2012revisiting} and restorations of revisions before the start of an article's fetched history, which lowers its recall against MediaWiki's tags. MediaWiki in turn skips some undone edits, for example when the reverting edit was itself reverted or does not count as approved~\cite{mediawiki_manual_reverts}, which lowers the measured precision. The target of a probe uses hindsight (Section~\ref{sec:statesdef}) and counts every reverted revision as wrong, whatever the reason for the revert. Risk gating relies on one coarse signal, whether the editor has a registered account; learned revert-risk scores~\cite{trokhymovych2023fair} could choose better, but we did not test them.

We did not run several practical alternatives: an update path with one ordered queue per document, one that refetches the source's latest text on every message, and a hold that acts on a revert as soon as its message arrives. All runs used one machine, and speed and recovery times reflect our Python implementation. We tested snapshot commits with one writer and readers in its process, and readers on other machines remain untested. On the \BGateTierGB\,GB tier, the index-free replay's record of when each revision is served is identical to the full update path's for Full history, \sys\ and their variants, but we did not compare larger tiers.

\section{Conclusion}
\label{sec:conclusion}
On real Wikipedia histories with simulated delays, policies that overwrite chunk positions, or that delete a document's old chunks in the order revisions become ready, left pages that stayed wrong after all messages were handled. Policies that apply whole revisions in edit order did not, and nearly all their errors were revisions that a later edit undoes. A hold hides most edits undone within minutes but barely shortens the time undone edits are served, and it delays every revision: a 10-minute hold adds \HoldTenMinDelay\ minutes on average.

We therefore recommend that RAG systems apply whole revisions in edit order, publish each update all at once when readers run during writes, and treat a short hold as a filter for fast reverts, not as a defense against slower bad edits. Chunk validity intervals make a full history affordable: \BPointsfullhistory\ index vectors at 1\,GB (full copies: \BPointstxtravel; current pages: \BPointsdocguard) and \STTenfullhistoryPoints\ at 10\,GB (current pages: \STTendocguardPoints).

\section*{Acknowledgment}
The authors used Claude (Anthropic), an AI assistant, to revise and extend the code, run the experiments, and draft and revise parts of the text in Sections I to VIII, Figs.~1 to 4 and Tables~I and II. The authors designed the study, reviewed all code and text, verified every number and citation, and take full responsibility for the paper.
\balance
\Urlmuskip=0mu plus 1mu   
\bibliographystyle{IEEEtran}
\bibliography{references}

\end{document}